\documentclass[journal,twoside,web]{ieeecolor}
\usepackage{generic}
\usepackage{amsmath,amssymb,amsfonts}
\usepackage{graphicx}
\usepackage{algorithm,algorithmic}
\makeatletter
\let\NAT@parse\undefined
\makeatletter
\usepackage{hyperref}
\usepackage{textcomp}
\usepackage{booktabs, multirow}
\usepackage{url}
\usepackage{color}
\usepackage{orcidlink}

\def\BibTeX{{\rm B\kern-.05em{\sc i\kern-.025em b}\kern-.08em
    T\kern-.1667em\lower.7ex\hbox{E}\kern-.125emX}}
\begin{document}
\title{Detecting Alzheimer's Disease from Speech with Whisper: Dual Acoustic-Linguistic Analysis and Contextual Coherence via Full-Transcript Prompting}
\author{Jinpeng Li\orcidlink{0000-0003-0789-4476} and Wei-Qiang Zhang\orcidlink{0000-0003-3841-1959},~\IEEEmembership{Senior Member,~IEEE}
\thanks{This work was supported by the National Natural Science Foundation of China under Grant No. 62276153. \emph{(Corresponding author: Wei-Qiang Zhang.)}}
\thanks{The authors are with the Department of Electronic Engineering, Tsinghua University, Beijing 100084, China (e-mail: lijp22@mails.tsinghua.edu.cn, wqzhang@tsinghua.edu.cn). W.-Q. Zhang is also with the Institute for Embodied Intelligence and Robotics, Tsinghua University.}
}

\maketitle

\begin{abstract}
Alzheimer's disease (AD), a progressive neurodegenerative disorder exhibiting accelerating prevalence in aging societies, necessitates innovative early detection methods to enable timely clinical interventions.
This study presents a novel framework leveraging Whisper---a state-of-the-art multilingual speech recognition model---for comprehensive AD detection through dual acoustic-linguistic analysis and systematic transfer learning optimization. To overcome Whisper's contextual fragmentation in segmented speech processing, we develop a Full-Transcript Prompting (FTP) strategy that establishes cross-segment contextual coherence using complete dialogue transcripts as semantic anchors. 
The framework introduces three key innovations: 1) Dual-mode feature extraction combining Whisper's acoustic embeddings with linguistically informed text analysis, 2) Architecture-preserving transfer learning that fully utilizes Whisper's pretrained parameters without structural modification, and 3) Multilingual extension through joint training and enhanced fine-tuning strategies.
Our approach achieves relative performance improvements of 1.8\%-11\% across multiple parameter configurations, yielding benchmark results of 85.92\% accuracy and 86.11\% F1-score on the ADReSSo dataset. On the low-resource ADReSS-M dataset, the aggregated vote result is treated as the primary metric and achieves 60.87\% accuracy, while the best-seed result reaches 67.39\% accuracy.
\end{abstract}

\begin{IEEEkeywords}
Whisper, transfer learning, Alzheimer's disease (AD) detection
\end{IEEEkeywords}

\section{Introduction}

\IEEEPARstart{A}{lzheimer's} disease (AD), a progressive neurodegenerative disorder characterized by an insidious onset, has witnessed escalating global prevalence paralleling the aging population trend. Epidemiological data reveal that approximately 55 million individuals worldwide were affected by dementia in 2019, with projections by the World Health Organization (WHO) indicating this figure may escalate to 139 million by 2050 \cite{world_report24}. The neurodegenerative diseases will overtake cancer to become the second leading cause of death \cite{gammon2014}. 
The pathogenesis involves progressive neurodegeneration marked by distinctive neuropathological alterations, leading to progressive cognitive deficits and impaired communication abilities. Clinical evidence demonstrates that early therapeutic intervention can effectively decelerate disease progression. This underscores the importance of establishing reliable diagnostic protocols for early detection of preclinical and prodromal AD stages \cite{porsteinsson2021diagnosis,Li2026}, emphasizing the critical need for accurate cognitive assessment in populations at elevated risk.

The diagnostic methods for AD detection are diverse, including procedures such as medical cerebrospinal fluid analysis \cite{Selkoe2011}, assessments based on magnetic resonance imaging (MRI) \cite{acharya2019automated}, and identifying key genetic variants \cite{Hamed2025}. While the latter can be evaluated using deep learning techniques \cite{10447054}, these methods still lack widespread applicability. 
A recent study has proposed that the $\varepsilon4$ allele of the apolipoprotein E gene (ApoE4) homozygosity should be regarded not merely as a risk factor, but as a defining genetic signature of a distinct form of Alzheimer's disease \cite{Fortea2024}. However, the clinical utility of APOE genotyping for population-level screening is limited by practical constraints: genetic testing requires specialized laboratory equipment and trained personnel, making it costly and logistically challenging to implement at scale. 
In clinical practice, cognitive assessments such as the Montreal Cognitive Assessment (MoCA) \cite{moca2005} provide a more direct measure of a patient's current functional status. Nevertheless, the MoCA requires face-to-face administration by trained personnel, a limitation that renders large-scale or frequent cognitive screening impractical, particularly in the context of population-wide or remote monitoring applications.

Recently, there has been extensive research on speech-based methods for AD detection \cite{garcia2020,Luz20ADReSS,luz2021detecting,Shah2023,luz2023multilingual,ChenXC2023_DZXB,Pereztoro2024,Taher2025}, which holds promise as a foundation for large-scale Alzheimer's screening. 
Compared to healthy individuals, patients exhibit a reduction in the use of concrete nouns, an increase in the use of function words, and significant changes in their vocabulary. Additionally, patients tend to demonstrate more frequent pauses in their speech, with longer intervals between these pauses. Furthermore, their utterances often contain multiple repetitions and pronunciation errors \cite{yuan2020disfluencies,croot2000phonological}.
The development of robust speech-based detection systems for AD requires consideration of both acoustic-prosodic characteristics derived from raw speech signals \cite{ChenXC2023_DZXB} and systematic linguistic-semantic content analysis \cite{li2025}. 
The current commonly used approach involves extracting acoustic or linguistic features from spontaneous speech and using various classifiers or deep neural networks for learning \cite{luz2021detecting,pan2021using,gomezzaragoza23_interspeech,PuY2025_ICASSP}, especially using various pre-trained language models that significantly improve the results  \cite{zhu2021wavbert,agbavor2022predicting,wang2023exploiting,ChenXC2024_DZXB,pereztoro24is}. Several studies have utilized manually designed feature sets \cite{talkar24_interspeech,wang2024cross,melistas23is}, demonstrating that linguistic features may be more effective than acoustic ones \cite{talkar24_interspeech}. Thus, the challenges of effectively transcribing speech to text in the context of AD \cite{hu2024self} and optimizing the utilization of these transcriptions have become important topics of investigation among several researchers. There has been a growing interest in employing large-scale language models for the AD detection \cite{botelho24_interspeech,chen24i_interspeech,agbavor2024}.

This study investigates the application of the large-scale multilingual speech recognition model Whisper \cite{radford2022robust} for AD detection. 

1) First, we study two primary approaches for AD detection: leveraging Whisper's acoustic feature extraction capabilities by integrating them into downstream neural networks, and fine-tuning language models using transcripts generated by Whisper, with a focus on assessing the diagnostic relevance of various linguistic features.

2) Second, we propose a novel transfer learning framework that utilizes the Whisper model without any architectural modifications to detect AD. This approach fully exploits Whisper's pre-trained parameters without introducing auxiliary layers or external components. We introduce a new mechanism called Full-Transcript Prompting (FTP), which enables comprehensive semantic analysis by incorporating the full dialogue context.

3) Third, we extend our methodology to multilingual and extreme low-resource language scenarios, presenting a multilingual joint training strategy and an FTP-enhanced fine-tuning approach to improve cross-lingual generalization and performance under limited data conditions.

A preliminary version of this work has been reported \cite{li2024whisper}.

\section{AD Datasets and Whisper Model}

\subsection{AD Datasets}

In this section, we introduce the multilingual Alzheimer’s disease (AD) datasets used in our study: ADReSSo (English) \cite{luz2021detecting}, NCMMSC-AD (Chinese) \cite{ChenXC2023_DZXB}, Ivanova (Spanish) \cite{ivanova2022}, and ADReSS-M (Greek) \cite{luz2023multilingual}. Table~\ref{tab:datset} provides an overview of each dataset.

Each dataset consists of two clinically defined groups: individuals who are cognitively normal (CN) and those diagnosed with probable Alzheimer's disease (AD). To facilitate the binary classification experiments, samples labeled as Mild Cognitive Impairment (MCI) in the NCMMSC-AD and Ivanova datasets were reclassified as AD. All audio recordings were uniformly preprocessed by downsampling to 16 kHz, ensuring compatibility with common audio analysis pipelines.

Our experimental framework follows a two-stage approach: 1) monolingual benchmarking using the ADReSSo dataset, followed by 2) a cross-linguistic comparative analysis involving all four language-specific corpora.

%

\begin{table}[htp]
    \centering
    \caption{Summary of the AD datasets used in our study.}
    \label{tab:datset}
    \scalebox{0.95}{
    \begin{tabular}{lllll}
    \toprule 
        \multirow{2}{*}{Dataset} & \multirow{2}{*}{Language} & \multicolumn{2}{c}{Samples} & \multirow{2}{*}{Main Content}  \\
        ~&~&Train&Test&~ \\
        \midrule
        ADReSSo & English & 166 & 71	&  cookie-theft description \\ 
        NCMMSC-AD  & Chinese & 280 & 119 &  multi-task \\ 
        Ivanova  & Spanish & 226 & 57 & story retelling\\ 
        ADReSS-M& Greek & 8 & 46 & picture description\\       
    \bottomrule
    \end{tabular}
    }
\end{table}

\subsubsection{ADReSSo}

\begin{figure}[htp]
  \centering
  \includegraphics[width=0.8\linewidth]{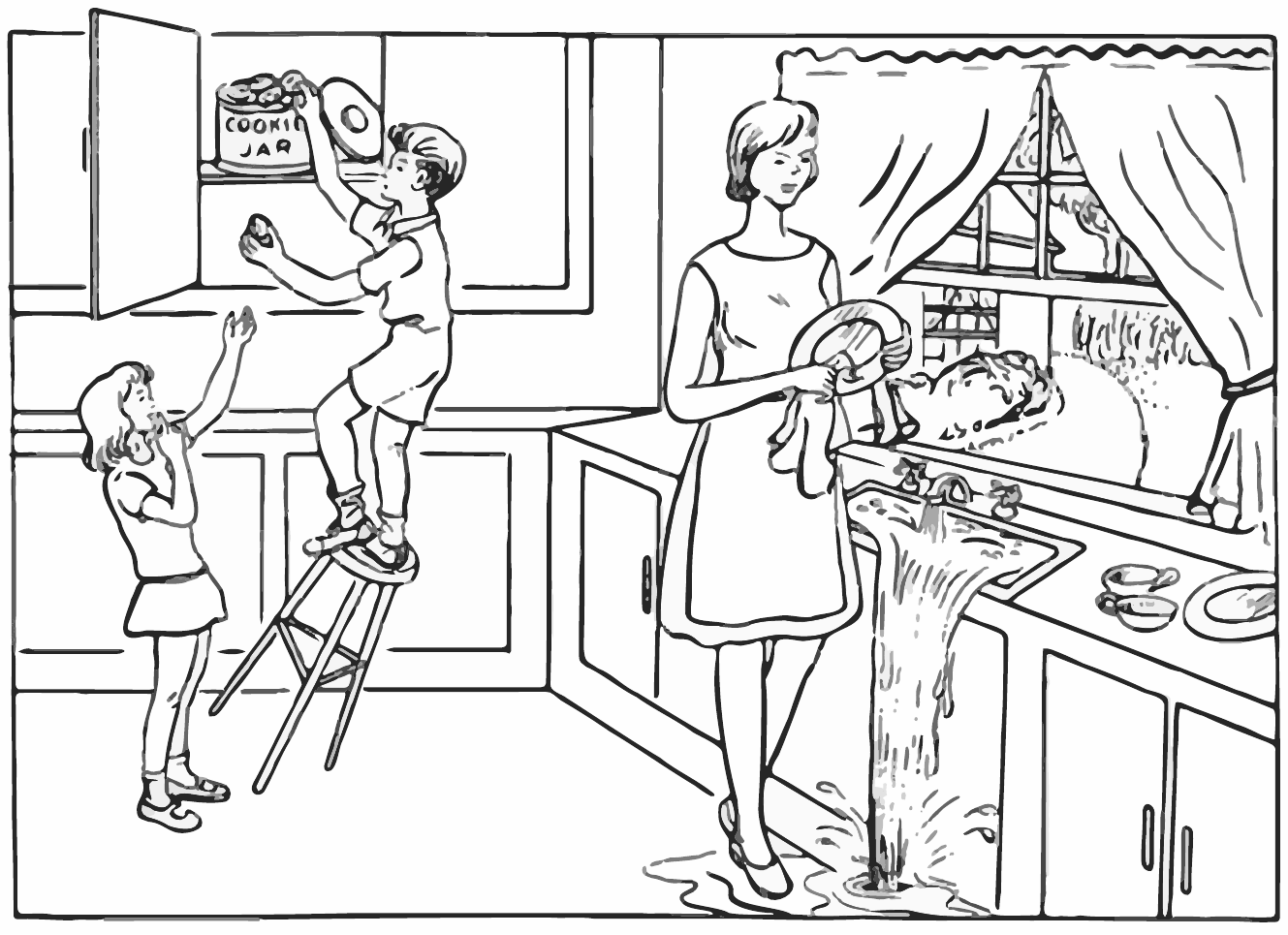}
  \caption{The ``Cookie Theft" picture used in the Boston Diagnostic Aphasia Exam (BDAE) \cite{goodglass2001bdae}.}
  \label{fig:cookie}
\end{figure}

The data were sourced from the ADReSSo Challenge \cite{luz2021detecting}, consisting of audio recordings in which participants described the ``Cookie Theft" picture from the Boston Diagnostic Aphasia Examination (BDAE) \cite{goodglass2001bdae}, as illustrated in Fig.~\ref{fig:cookie}. The recordings capture interactions between the experimenter and participants, preserving both instructional prompts and spontaneous conversational segments.

The dataset comprises 237 samples, divided into training ($n=166$) and test ($n=71$) subsets. Both subsets maintain demographic balance with respect to gender, age distribution, and diagnostic categories.

\subsubsection{NCMMSC-AD}

The NCMMSC-AD dataset, obtained from the 2021 NCMMSC Alzheimer's Disease Recognition Challenge\footnote{\url{https://github.com/THUsatlab/AD2021}}, consists of extended Chinese audio recordings that involve various tasks such as picture description and vocabulary articulation. 

\subsubsection{Ivanova}

The Ivanova dataset comprises speech recordings collected from a cohort of native European Spanish speakers with diverse cognitive profiles\footnote{\url{https://dementia.talkbank.org/access/Spanish/Ivanova.html}}. 

\subsubsection{ADReSS-M}

For tasks involving low-resource languages, we utilized the ADReSS-M dataset from the ICASSP 2023 SPGC Challenge \cite{luz2023multilingual}, which includes a development set and a test set of Greek AD recordings.

For ADReSS-M, which is a real low-resource case, the official training data consist of just 8 audio samples from the dev set.

\subsection{Whisper Model}

Whisper \cite{radford2022robust}, a Transformer-based multilingual universal speech processing framework, comprises five progressively scaled variants: Tiny (39M), Base (74M), Small (244M), Medium (769M), and Large (1.55B parameters). Trained on a vast multilingual corpus comprising 680k hours of supervised audio data, the model demonstrates multifunctional capabilities including cross-lingual speech recognition, speech translation, language identification, and voice activity detection. Benchmark evaluations confirm Whisper's state-of-the-art performance across multiple speech processing tasks.

Notably, subsequent studies reveal two critical attributes: 1) Whisper's latent representations demonstrate exceptional robustness to acoustic variations \cite{gong2023whisper}, enabling effective adaptation to audio classification tasks, and 2) The model exhibits remarkable transfer learning potential for spoken language understanding through parameter-efficient adaptation \cite{wang23ga_interspeech}. This versatility enables novel applications in speech-centric clinical computing.

Architecturally, Whisper processes audio in fixed 30-second temporal windows through padding/truncation during training and inference. While offering iterative decoding for long-form transcription via contextual chaining, the model maintains this temporal constraint during transfer learning adaptation --- a crucial consideration for task-specific fine-tuning.

\section{Leveraging Whisper as Feature Extractor or Transcription Engine}
\label{sec:feature}

AD detection through spontaneous speech analysis primarily employs two principal methodologies: acoustic feature analysis and linguistic pattern extraction \cite{luz2021detecting}. Recent advances reveal that Whisper's encoder demonstrates excellent cross-task generalization capabilities in audio representation learning \cite{shi2023ml}. Building on these foundations, our investigation first examines both conventional detection paradigms (acoustic and linguistic analysis) through the lens of Whisper's dual capabilities as both feature extractor and transcription engine.

\subsection{Acoustic Features + Classification Network}
\label{sec:acoustic}

Extracting effective features through various methods is a common approach in speech classification tasks. For instance, the baseline of the ADReSSo challenge \cite{luz2021detecting} utilized the eGeMAPS feature set \cite{eyben2015geneva}. Previous research has also investigated the application of unsupervised pre-training models, such as wav2vec2.0 \cite{baevski2020wav2vec}, to extract features that are subsequently input into downstream models for AD detection \cite{zhu2021wavbert, ying2023multimodal}. Additionally, some studies have employed rule-based vocabulary analysis to extract Z-scores as features \cite{wang2024cross}. In this subsection, we explore the efficacy of features extracted from the encoder of the Whisper model.

\subsubsection{Audio Preprocessing}
\label{sec:pre}

In the ADReSSo dataset, since the majority of audio recordings exceed 30 seconds in duration, audio segmentation preprocessing becomes essential. Our processing pipeline consists of three key steps: First, we perform transcription using the Large Whisper model, which inherently segments long audio into smaller units termed \emph{decoding segments} through its interface. Subsequently, these decoding segments are systematically merged into larger \emph{merged segments} following two criteria: 1) sequential merging adopts a greedy strategy to maximize segment length while strictly maintaining the 30-second upper limit; 2) last segments shorter than 15 seconds are discarded to eliminate unstable predictions. Finally, these processed merged segments serve as input units for model training and testing. For final prediction aggregation, we implement a majority voting mechanism that combines the results from all merged segments belonging to the same original audio recording.

\subsubsection{Entire Architecture}

\begin{figure}[htp]
  \centering
  \includegraphics[width=0.6\linewidth]{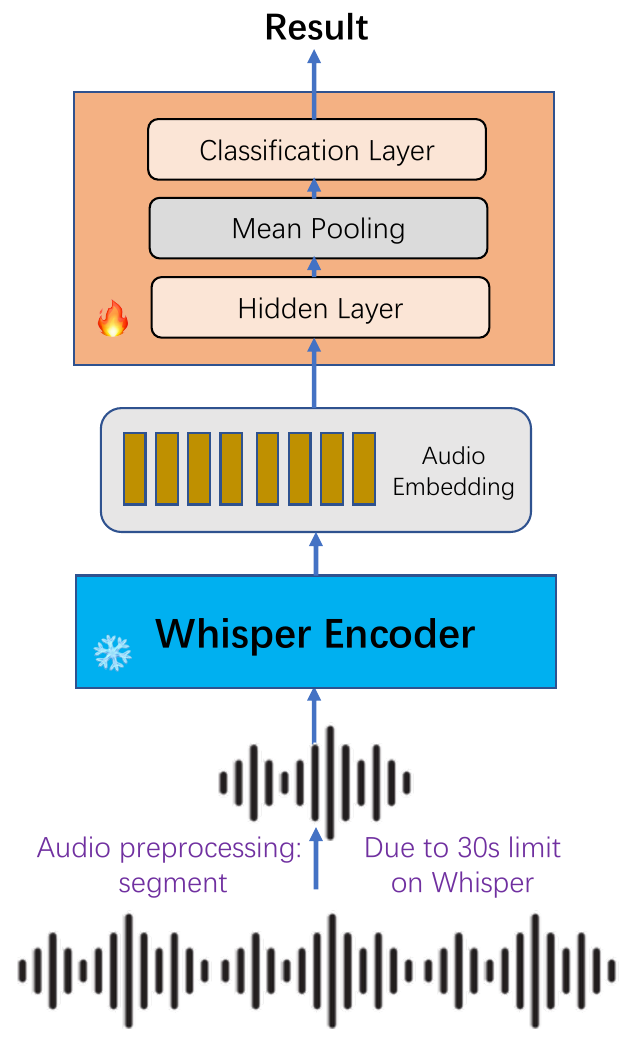}
  \caption{The architecture of the Whisper Encoder-based extraction of embedding inputs to the downstream model for classification.}
  \label{fig:classifer}
\end{figure}

As shown in Fig. \ref{fig:classifer}, the audio recordings are preprocessed and segmented into clips, which are then fed into the Whisper encoder for acoustic feature extraction. Multiple scales of Whisper's encoder were tested in the experiment. Subsequently, a mean pooling-based classification network generates the output results. The classification network is designed to be consistent with the downstream networks used for simpler tasks such as intent classification and emotion recognition in SUPERB \cite{yang2021superb}. The audio embedding first passes through a hidden mapping layer, producing a 256-dimensional feature vector, which is then pooled across the temporal dimension using mean pooling. Finally, a linear layer transforms the pooled features into classification results, with the training process employing cross-entropy loss.

\subsection{Linguistic Features + Language Model}
\label{sec:linguistic}

\begin{figure}[h]
  \centering
  \includegraphics[width=\linewidth]{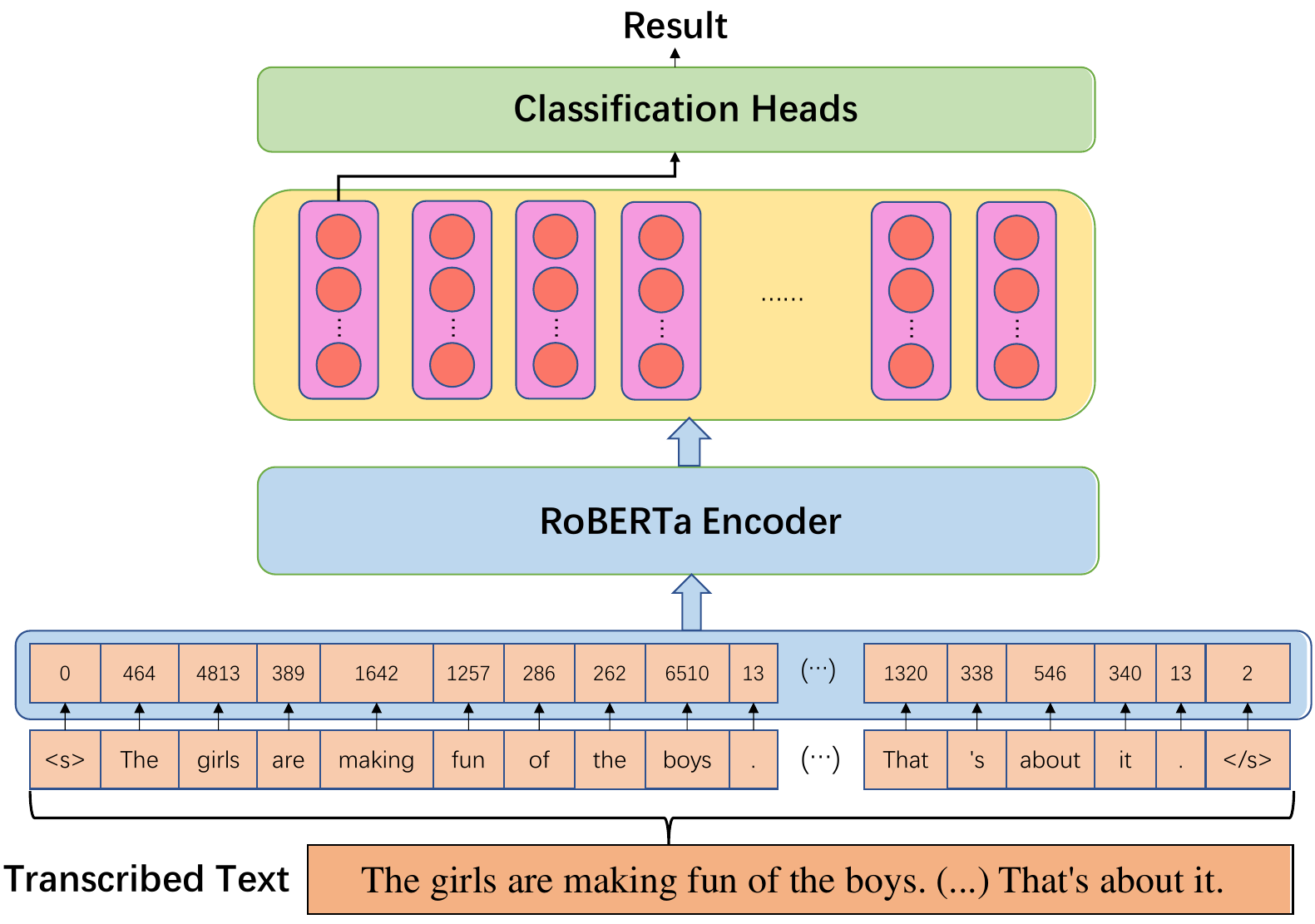}
  \caption{The logical architecture of the downstream model.}
  \label{fig:downstream}
\end{figure}

Whisper exhibits excellent transcription performance in English, with the Large model achieving a word error rate (WER) of just 2.7\% on the classic English speech recognition benchmark, LibriSpeech \cite{panayotov2015librispeech} test-clean subset \cite{radford2022robust}. Moreover, Whisper is capable of transcribing interjections, exclamations, and punctuation, which may implicitly convey information such as pauses. This capability could potentially facilitate AD detection, a topic that will be further analyzed and discussed in subsequent experiments. Methodologically, each recording segment in the dataset is provided as a complete input to Whisper to obtain the corresponding transcribed English text. The transcriptions from the training set will then be utilized to fine-tune downstream language models. In our process, the downstream model is a pre-trained RoBERTa \cite{liu2019roberta} model, while removing the next sentence prediction target, supporting training of longer sequences and dynamically changing the masking pattern applied to the training data. The overall logical architecture of the downstream model is shown in Fig.~\ref{fig:downstream}. 

\section{Unlocking Whisper's Potential Capabilities through Transfer Learning}
\label{sec:tl}

While the approaches described in Section \ref{sec:feature} utilize Whisper for acoustic feature extraction or automatic speech recognition (ASR) transcription, two fundamental limitations persist:
1) The acoustic-centric approach exclusively employs the encoder module, disregarding the pretrained decoder weights that encode vital language modeling capabilities crucial for semantic interpretation in cognitive assessments;
2) The transcription-based method operates without acoustic awareness, as text conversion inherently discards paralinguistic features including prosodic contours and vocal quality markers.

More critically, both paradigms necessitate domain adaptation through auxiliary classifiers to bridge the modality gap between low-level signal processing and high-level diagnostic inference. To overcome these constraints, we develop an integrated transfer learning framework that holistically activates Whisper's multimodal competencies --- synchronously processing acoustic patterns, linguistic content, and their cross-modal interactions --- while maintaining architectural integrity without additional layers or supplementary models.

\subsection{Transfer Learning (TL)}

Transfer Learning is a powerful machine learning paradigm where knowledge gained while solving one problem is stored and applied to a different but related problem \cite{Raina2006}. Instead of training a model from scratch, which requires massive amounts of data and computational resources, transfer learning leverages a pre-trained model---a model already trained on a large benchmark dataset. The core idea is that the patterns and representations learned for the first task are often broadly useful and can serve as a foundational starting point for the new task.

Transfer learning enables knowledge transfer from source domains to target domains through adaptation of pre-trained models. Given the data scarcity challenge in AD detection, leveraging large-scale pre-trained models with parameter-efficient fine-tuning emerges as a viable strategy \cite{Tamm2023}. Building upon prompt-based adaptation techniques \cite{gao2021making,schick2021s} originally developed for natural language processing (NLP) field, we propose a novel paradigm that repurposes Whisper's end-to-end architecture for AD detection without architectural modifications. This approach capitalizes on Whisper's native text generation capacity by directly mapping diagnostic labels to textual targets, circumventing the need for additional classification layers.

We list the implementation details as follows:

1) Model Fine-Tuning: We employed the fine-tuning of Whisper using each ``merged segment" (as described in Subsection \ref{sec:pre}) obtained from the training set. To retain the knowledge of the original model to some extent, we chose to freeze the encoder layers of Whisper during the fine-tuning process. 

2) Label Encoding: The target for each segment is a text sequence that includes the prefix \emph{ADReSSo classification:} followed by the label \emph{ Alzheimer} or \emph{ Normal}  (see Fig. \ref{fig:exmaple}), where each label corresponds to a different individual token.

3) Inference Protocol: During the testing of each merged segment, we also used \emph{ADReSSo classification:} as the decoding prefix to predict the subsequent labels. Final audio-level predictions derive from majority voting across all constituent merged segments.

This \emph{Whisper-TL} (Transfer Learning) framework operates independently of ASR-generated transcripts throughout the pipeline, establishing a pure end-to-end learning paradigm from speech inputs to diagnostic outputs. {The flowchart of the Whisper-TL is illustrated in Fig. \ref{fig:flowchart-Whisper-TL}.

\begin{figure}[hbt]
\centering
\includegraphics[width=240px]{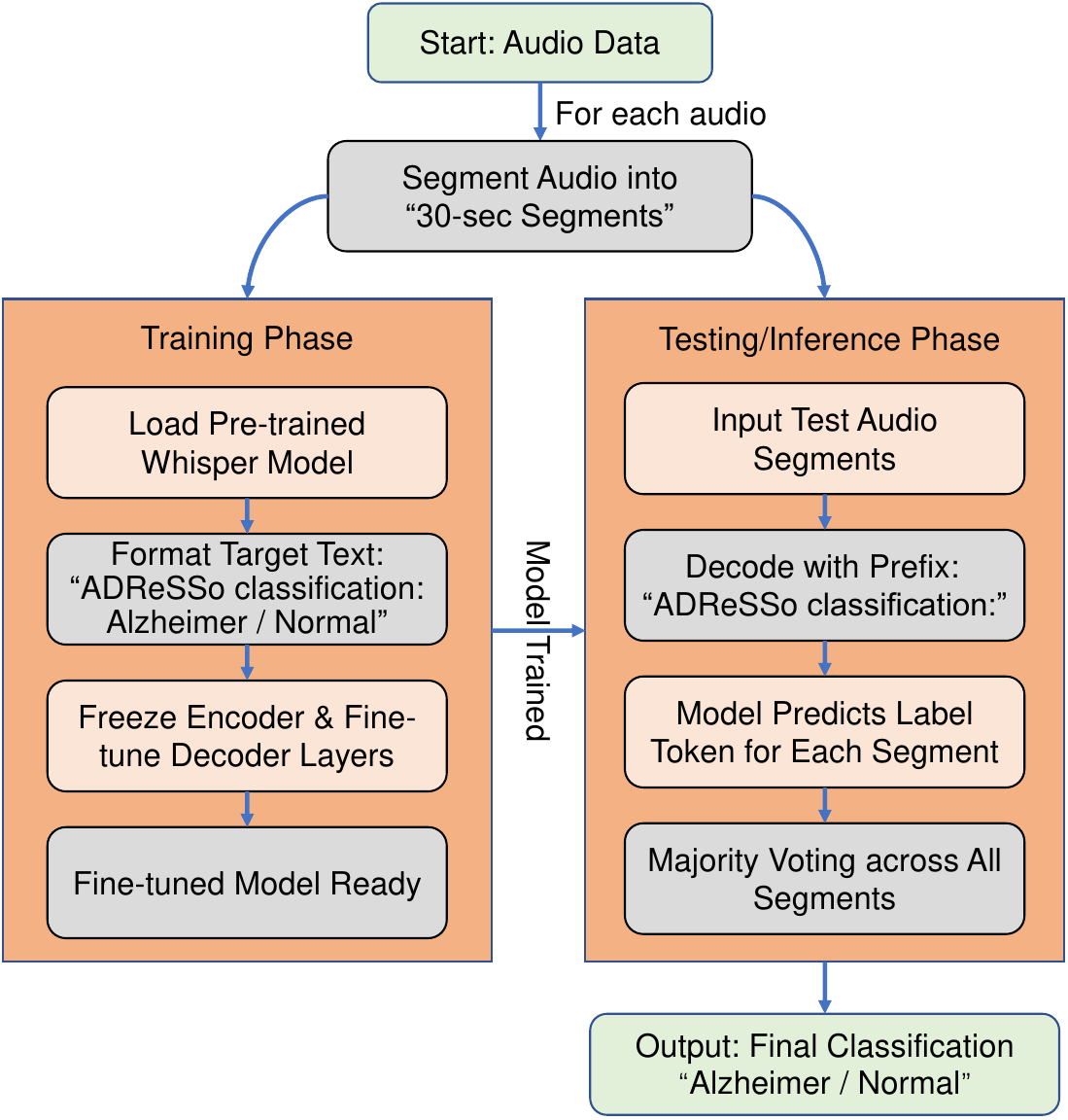}
\caption{The flowchart of the proposed Whisper-TL.}
\label{fig:flowchart-Whisper-TL}
\end{figure}

\subsection{Full-Transcript Prompting (FTP)}

While segment-level transfer learning with Whisper (as in Whisper-TL) proves viable, it introduces inherent locality constraints by restricting context perception to 30-second windows. To overcome this limitation, we propose a novel Full-Transcript Prompting (FTP) mechanism that integrates global textual context during fine-tuning. Formally, given an audio recording $\mathcal{X}$ with full transcript $\mathcal{T}$, we process its $k$ merged segments $\mathcal{X}_i$ through a context-aware prediction framework:
\begin{equation}
P(\mathcal{Y}_i | \mathcal{T}, \mathcal{X}_i) \rightarrow R_i
\end{equation}
where $\mathcal{Y}_i$ denotes decoded tokens and $R_i$ denotes the segment-level prediction. 

In standard segment-based prompting, the model predicts $R_i$ based only on the local acoustic context $\mathcal{X}_i$. The uncertainty in this prediction can be measured by the conditional entropy $H(\mathcal{Y}_i | \mathcal{X}_i)$.

In our proposed FTP method, the prediction is conditioned on both the local acoustics $\mathcal{X}_i$ and the global semantic context $\mathcal{T}$, i.e., $H(\mathcal{Y}_i | \mathcal{T}, \mathcal{X}_i)$.
According to properties of conditional entropy in information theory that \emph{conditioning never increases entropy} \cite{Alajaji18}, we have:
\begin{equation}
H(\mathcal{Y}_i | \mathcal{T}, \mathcal{X}_i) \leq H(\mathcal{Y}_i | \mathcal{X}_i)
\end{equation}
This inequality provides a theoretical motivation for FTP: conditioning on the entire transcript $\mathcal{T}$ cannot increase the conditional entropy in the idealized probabilistic sense, so additional transcript context may reduce uncertainty in predicting the segment $R_i$. 
This reduction in entropy (\(\Delta H = H(\mathcal{Y}_i | \mathcal{X}_i) - H(\mathcal{Y}_i | \mathcal{T}, \mathcal{X}_i) \geq 0\)) represents the conditional information gain, which is the theoretical basis for the improved contextual coherence and semantic anchoring in FTP.

Similarly, we can obtain
\begin{equation}
H(\mathcal{Y}_i | \mathcal{T}, \mathcal{X}_i) \leq H(\mathcal{Y}_i | \mathcal{T})
\end{equation}
which suggests that, in the idealized conditional-entropy sense, leveraging both Whisper's acoustic embeddings and text transcripts reduces the uncertainty in predicting $R_i$. This supports the intuition that these heterogeneous modalities provide complementary information.

During the actual implementation, the model's ability to balance acoustic and semantic information emerges from two concurrent attention mechanisms:
\begin{itemize}
    \item \emph{Cross-Attention} injects acoustic information into the decoder.
    
    \item \emph{Self-Attention} within the decoder processes the concatenated sequence: $[\text{prompt tokens}] + [\text{prefix tokens}] + [\text{previously generated label tokens}]$, allowing semantic context from the full transcript to influence the current hidden state.
\end{itemize}
Thus, at each generation step, the decoder state is a function of both the acoustic context and the semantic context. The actual ``weighting'' between these two streams is not a fixed parameter but a \emph{dynamic, context-dependent outcome} of the attention mechanisms, which dynamically compute attention weights to fuse acoustic features with semantic context from the full transcript. This design enables the model to weigh acoustic and semantic evidence in a context-sensitive manner.

The final audio-level diagnosis aggregates results through majority voting:
\begin{equation}
R = {\rm MajorityVote}(R_1, R_2, ..., R_k)
\end{equation}

We list the implementation details as follows (see Fig. \ref{fig:ftp-all}):

1) Prompt Engineering: Transcript text $\mathcal{T}$ (generated via Large Whisper's long-form transcription interface) is injected as non-trainable context preceding the \emph{\textless\textbar startoftranscript\textbar\textgreater} token, preserved identically in decoder inputs/targets.

2) Training Dynamics: The model learns to maintain transcript fidelity via teacher forcing until the \emph{\textless\textbar startoftranscript\textbar\textgreater} delimiter, then predicts diagnostic labels (see Fig. \ref{fig:exmaple}).

3) Inference Protocol: Test decoding requires both \emph{\textless\textbar startofprev\textbar\textgreater} prompts and full transcripts $\mathcal{T}$, enabling contextual grounding during label generation.

This \emph{Whisper-TL-FTP} (Full-Transcript Prompting) framework establishes Whisper as an audio-language model capable of joint acoustic-textual reasoning, analogous to Qwen-Audio \cite{chu2023qwen} but without architectural modifications. Crucially, it operates without ASR pipeline dependencies, maintaining end-to-end learnability from raw audio to clinical predictions.

\begin{figure}[htp]
  \centering
  \includegraphics[width=\linewidth]{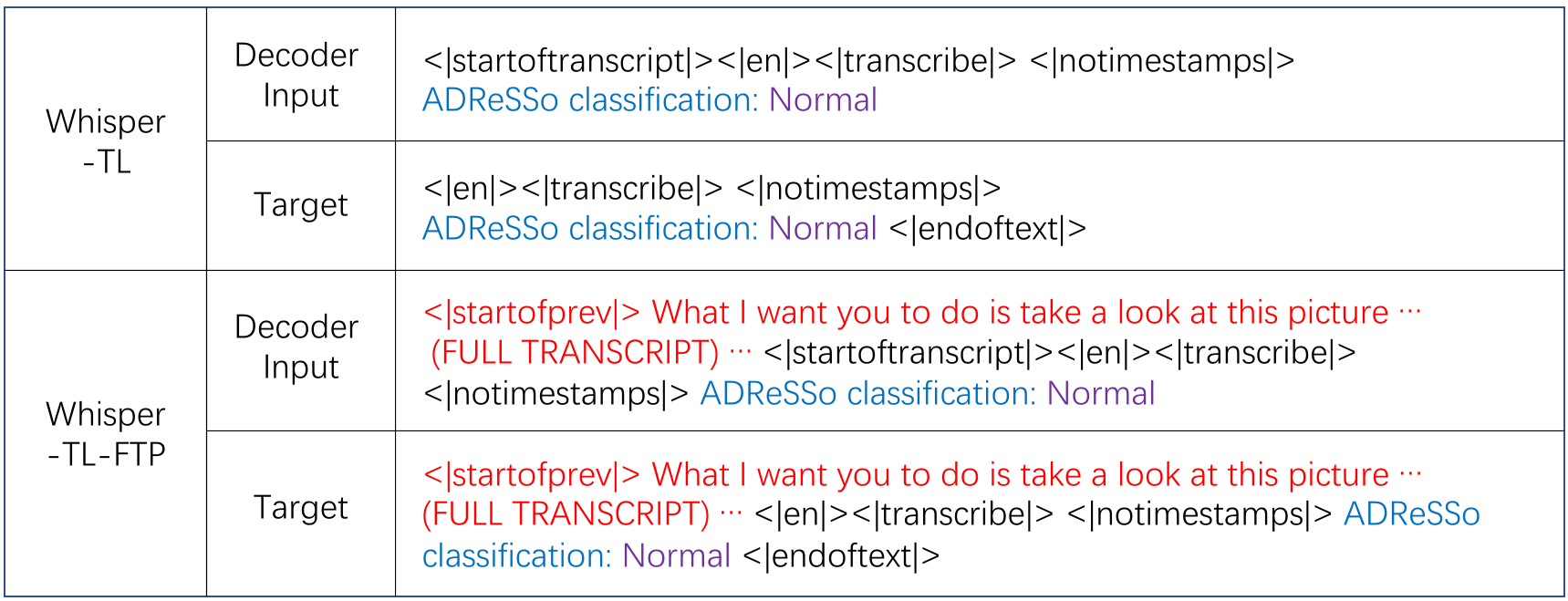}
  \caption{Examples of data samples when fine-tuning Whisper. (The \textcolor{red}{RED} text in the image represents the prompt, which is the transcription of the entire audio. The \textcolor[rgb]{0,0.44,0.75}{BLUE} text represents the prefix, and the \textcolor[rgb]{0.5,0,0.5}{VIOLET} text represents the classification label.)}
  \label{fig:exmaple}
\end{figure}

\begin{figure*}[htp]
  \centering
  \includegraphics[width=0.7\linewidth]{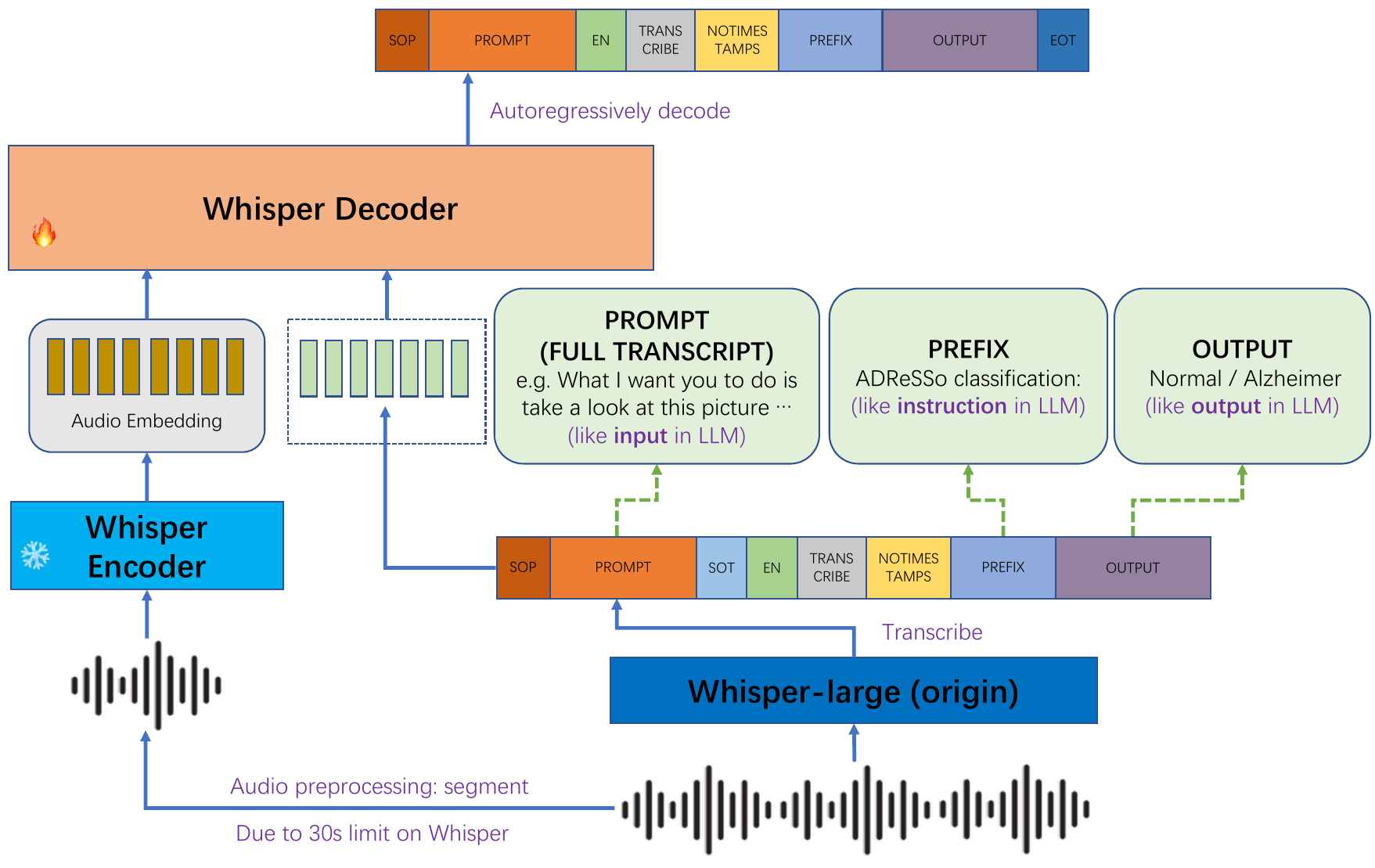}
  \caption{The overall architectural diagram of the proposed Whisper-TL-FTP.}
  \label{fig:ftp-all}
\end{figure*}

\section{Multilingual Joint Training and Fine-Tuning}
\label{sec:multilingual}

\subsection{Multilingual Joint Training}

We further apply our method in multilingual scenarios, exploring its potential benefits in extremely low-resource conditions. There have been studies conducted on AD detection in other languages such as dialects or low-resource languages \cite{ke2023feature,lin2024dementia,luz2023multilingual}, but research in multilingual contexts within the domain of spontaneous speech-based AD detection is currently scarce. We anticipate that our analyses in this area will contribute valuable insights toward establishing robust methods for AD detection.

Based on Whisper's transfer learning approach described in Section \ref{sec:tl}, we attempt multilingual joint training, utilising common audio features of AD patients across different languages. Our goal is to allow the model to efficiently learn common features at the audio level with less focus on semantics, thus across languages, so the Whisper-TL approach was chosen. In this study, we use AD audio datasets in three languages: English (ADReSSo), Chinese (NCMMSC-AD), and Spanish (Ivanova), which are close in the number of training samples. 

\subsection{FTP-Enhanced Fine-Tuning}

For the extreme low-resource scenario, such as ADReSS-M, the Greek AD dataset with only 8 samples for training, we propose multilingual joint training followed by FTP-enhanced fine-tuning method. It is difficult to make the model extract effective features for discriminating AD using only very low-resource data. In contrast, for the model after multilingual joint training, it will have the ability to detect AD across languages. This is somewhat similar to the multilingual self-supervised training in ASR \cite{ZhaoJ2022_JSTSP}.
On this basis, we performed FTP-enhanced fine-tuning: the Greek speech recordings of ADReSS-M after audio pre-processing and repeating 50 times were mixed with the joint multilingual training data as fine-tuning data, while FTP was enabled during the fine-tuning process to focus on specific semantic information based on the mastery of the generalised audio discriminative features. Transcripts are obtained based on Whisper's ability to translate multilingual speech into English, and the datasets for each language are transcribed or translated into English text as prompted in Whisper-TL-FTP via Whisper-Large. With this approach, the model can be further adapted to the language and task of the target domain and better results can be achieved.

\section{Comparison and Justification}
\label{sec:justification}

\subsection{Comparison with Parameter-Efficient Fine-Tuning Methods}

Our approach is different from parameter-efficient fine-tuning (PEFT) methods such as LoRA, Adapters, or Prefix-Tuning. While PEFT methods introduce small, task-specific parameters and keep the bulk of the pre-trained model frozen, our method leverages the full expressive capacity of the pre-trained decoder to adapt to the AD classification task without structural modifications or added modules.

The key motivation lies in the nature of the task: AD classification based on speech segments and full-transcript prompts requires deep, contextual, and multi-modal alignment between acoustic cues and linguistic content. By updating all decoder parameters, we allow the model to holistically adapt its language modeling and cross-modal alignment capabilities to the diagnostic task. In contrast, PEFT methods constrain updates to a small subset of parameters or inserted modules, which may limit the model's ability to reconfigure its reasoning process for this complex, out-of-domain task.

Let $\mathcal{D}$ denote the number of decoder parameters in Whisper. For example, the Whisper-medium model has ~769M parameters in total, with a significant portion in the decoder.

\begin{itemize}
  \item Full Fine-Tuning (Our Approach):
  
  Trainable parameters: All decoder parameters ($\approx \mathcal{D}$)
  
  Update form: $\theta_{\rm dec} \leftarrow \theta_{\rm dec} - \eta \nabla \mathcal{L}$
  
  \item LoRA (Low-Rank Adaptation) \cite{hu2022lora}:
  
  Trainable parameters: $2 \times r \times d_{\rm model}$ per layer, where $r \ll d_{\rm model}$

  Total trainable parameters: $\approx 0.01\% -  0.1\%$ of $\mathcal{D}$

  Update form: $W \leftarrow W + BA$, where $B \in \mathbb{R}^{d \times r}$, $A \in \mathbb{R}^{r \times k}$

  \item Adapters \cite{Houlsby2019peft}:
  
  Trainable parameters: $2 \times d_{\rm model} \times d_{\rm bottleneck}$ per layer
  
  Total trainable parameters: $\approx 0.1\% -  0.5\%$ of $\mathcal{D}$
  
  \item Prefix-Tuning \cite{li-liang-2021-prefix}:
  
  Trainable parameters: $l \times d_{\rm model} \times L$, where $l$ is prefix length, $L$ is number of layers
\end{itemize}

While PEFT methods drastically reduce the number of trainable parameters, they also restrict the adaptation to a low-rank or bottlenecked subspace. For tasks requiring comprehensive reconfiguration of semantic–acoustic relationships, such constrained adaptation may be insufficient.

Our method does not modify the architecture or add any new modules. Instead, it repurposes the entire pre-trained decoder for classification by treating it as a conditional text generator with acoustic and textual prompts. This allows us to:
\begin{itemize}
  \item Preserve the original Whisper architecture and its ability to align audio with text;

  \item Leverage the full capacity of the decoder to reinterpret both speech segments and full transcripts in a diagnostic context;

  \item Avoid the representational bottleneck imposed by PEFT methods.
\end{itemize}

\subsection{Robustness and Generalization}

The Whisper model was pre-trained on a massive and multilingual dataset and it inherits strong cross-lingual generalization from its pre-training. The generalization ability of our model is principled in the following ways:
\begin{itemize}
  \item Architectural Inductive Bias: The Transformer-based encoder-decoder architecture with cross-attention is inherently suited for modeling multilingual and multi-modal interactions.

  \item Shared Multilingual Representation Space: The model encodes all languages into a unified space, allowing knowledge transfer from high-resource to low-resource languages—and, by extension, from general speech recognition to paralinguistic tasks like AD detection.

  \item Prompt-Based Context Conditioning: By using full transcripts as prompts, we explicitly guide the model to focus on semantic and acoustic consistency rather than language-specific artifacts.
\end{itemize}
These characteristics provide a theoretical underpinning for the strong cross-domain and cross-lingual generalization.

In addition, although the Whisper model was optimized for ASR, its encoder learns general acoustic representations, such as phonemes, prosody, and speaker traits, that are also highly relevant for detecting AD-related disfluencies, pauses, and articulation changes. This transferability is supported by recent studies (e.g., Dynamic-SUPERB \cite{Huang2024}) showing that the frozen Whisper encoder performs well on various audio classification tasks.

\subsection{Error Propagation Analysis}

Let $R_i$ be the prediction for the $i$-th audio segment, and $R = {\rm MajorityVote}(R_1, R_2..., R_k)$ be the final aggregated prediction.

Assume a segment-level error rate $\epsilon$, representing the probability that a single segment is misclassified due to acoustic degradation, speech disfluency, or background noise. This binomial model assumes that segment-level errors are independent and identically distributed. In the FTP setting, however, segments share the same full-transcript context, so this independence assumption may not strictly hold; the analysis should therefore be interpreted as a simplified motivation.

The probability that the majority vote fails is then bounded by the probability that more than $k/2$ segments are misclassified. This can be modeled using a binomial cumulative distribution function:
\begin{equation}
P_{\rm SystemError} \le \sum_{m=k/2}^{k} \binom{k}{m} \epsilon^m (1-\epsilon)^{k-m}
\end{equation}

This formula shows that as the number of segments $k$ increases, the system-level error rate $P_{\rm SystemError}$ decreases exponentially for reasonable segment-level error rates $\epsilon < 0.5$. This demonstrates the inherent robustness of our multi-segment voting framework against sporadic acoustic degradation.

Furthermore, the FTP method conditions each segment's prediction on the full transcript $\mathcal{T}$, which may reduce the effective segment-level error rate in practice. We denote this context-aware error rate by $\epsilon'$. If $\epsilon'$ is lower than $\epsilon$, the same binomial voting argument suggests that the final system error can be further reduced.

This mathematical reasoning formalizes why our system maintains robustness even when individual segments are unreliable, which is a common scenario in clinical settings.

\section{Experimental Setup}

\subsection{Training Details}

For the Acoustic Features + Classification Network approach (Subsection \ref{sec:acoustic}), we conducted experiments on Whisper models of different sizes, including Base, Small, Medium, and Large, in order to analyze the impact of model scale on experimental performance. During the training process, we froze the encoder of Whisper and fine-tuned only the downstream classification network. We used the cross entropy loss function and optimized it with the AdamW optimizer. The remaining hyperparameters were set as follows: (epoch: 15, batch size: 16, learning rate: 0.001, weight decay: 0.01, warmup steps: 2, and Adam epsilon: $1.0 \times 10^{-8}$).

For the Linguistic Features + Language Model approach (Subsection \ref{sec:linguistic}), we employed the Whisper Large model to generate transcriptions from speech. Experiments were conducted using both Base and Large versions of the RoBERTa model, with a maximum input token size set at 512. This configuration ensured that no transcriptions were truncated or discarded. The loss function was likewise a cross-entropy loss. The experiment was implemented using \emph{fairseq} \cite{ott2019fairseq} with the following hyperparameters: (update number: 2000, batch size: 4, learning rate: $1.0 \times 10^{-5}$, weight decay: 0.1, Adam epsilon: $1.0 \times 10^{-6}$, and dropout: 0.1).

For the transfer learning method (Section \ref{sec:tl}), we also conducted experiments using Whisper models of different sizes, including Base, Small, Medium, and Large. During the training process, we froze the encoder and performed fine-tuning only on the decoder. We used the cross entropy loss function and optimized it with the AdamW optimizer. The remaining hyperparameters were set as follows: (epoch: 15, batch size: 16, learning rate: 0.0001, weight decay: 0.01, and Adam epsilon: $1.0 \times 10^{-8}$). When the prompt is enabled, due to length limitations, it is set to the last 335 tokens of the full transcript after being encoded by the tokenizer. 

For the multilingual joint training and fine-tuning (Section~\ref{sec:multilingual}), due to the increased number of datasets, the number of epochs has been reduced to 5. Based on the previous results, the scale of the Whisper models used for training was chosen to be Medium. Additionally, the prefix has been modified to ``AD classification" to better align with the multi-dataset scenario.

The hyperparameters used for the training are listed in Table~\ref{tab:hyperparameter}.
All the experiments were conducted on a single GPU (GeForce RTX 3090 24GB) for training and testing. For the Whisper-TL-FTP method with a medium-scale model, one training epoch on the ADReSSo dataset takes approximately 100 seconds. For the trained model, the inference time for a 30-second audio segment is about 0.44 seconds. After sufficient training, the models achieved convergence, and we selected the final checkpoint for evaluation.

Considering the limited size of the dataset, using different random seeds may lead to different results. To improve reliability, we followed the approach described in \cite{yuan2020disfluencies,gomezzaragoza23_interspeech}, conducted 10 experiments using different random seeds (0 - 9). For each test sample, we aggregated all the votes to obtain the final prediction (denoted as ``vote"). 
This aggregated result is treated as the primary metric because it does not require any post-hoc selection based on test performance. In addition to this, we also give the results of using the best single model from all random seeds (denoted as ``best"). The ``best" model is selected post-hoc according to its test-set accuracy and, in case of tied accuracy, according to the value of F1 when AD is chosen as the positive.

\begin{table}[htp]
  \caption{The hyperparameters used for the training.}
  \label{tab:hyperparameter}
  \centering
  \scalebox{0.9}{
  \begin{tabular}{lcc}
    \toprule
    \textbf{Method}&  \textbf{Hyperparameter} & \textbf{Value}               \\
    \midrule
    \multirow{5}{*}{Acoustic Features + Classification Network} & epoch & 15 \\
    ~& batch size & 16 \\
    ~& learning rate & 0.001 \\
    ~& weight decay & 0.01 \\
    ~& Adam epsilon & $1.0 \times 10^{-8}$ \\
    \midrule
    \multirow{6}{*}{Linguistic Features + Language Model} & update number & 2000 \\
    ~& batch size & 4 \\
    ~& learning rate & 0.00001 \\
    ~& weight decay & 0.1 \\
    ~& Adam epsilon & $1.0 \times 10^{-6}$ \\
    ~& dropout & 0.1 \\
    \midrule
    \multirow{5}{*}{Transfer Learning}  & epoch & 15 \\
    ~& batch size & 16 \\
    ~& learning rate & 0.0001 \\
    ~& weight decay & 0.01 \\
    ~& Adam epsilon & $1.0 \times 10^{-8}$ \\
    \midrule
    \multirow{5}{*}{Multilingual Joint Training} & epoch & 5 \\
    ~& batch size & 16 \\
    ~& learning rate & 0.0001 \\
    ~& weight decay & 0.01 \\
    ~& Adam epsilon & $1.0 \times 10^{-8}$ \\
    \bottomrule
  \end{tabular}
  }
\end{table}

\subsection{Related Methods for Comparison}

In this paper, our methods are compared with four related methods, presented in two groups.

1) Group 1, without ASR transcripts, was used to compare Whisper-TL:
\begin{itemize}
\item The baseline \cite{luz2021detecting} for the ADReSSo Challenge which uses \emph{eGeMAPS} \cite{eyben2015geneva} as acoustic feature and support vector machine (SVM) as the downstream classifier.
\item A system \cite{pan2021using} which uses wav2vec2.0 to extract the acoustic features and tree bagger (TB) as the downstream classifier.
\end{itemize}

2) Group 2, with ASR transcripts, was used to compare Whisper-TL-FTP:
\begin{itemize}
\item The baseline \cite{luz2021detecting} for the ADReSSo Challenge which uses transcripts obtained from Google Cloud-based Speech Recogniser as linguistic features and Support Vector Machine (SVM) as the downstream classifier; Late fusion of acoustic and linguistic models.
\item WavBERT \cite{zhu2021wavbert} which uses transcripts obtained from fine-tuned wav2vec2.0 ASR and BERT \cite{devlin2018bert} as the downstream model; The method of adding sentence-level pauses to ASR transcripts.
\end{itemize}

\section{Experimental Results}

\subsection{Acoustic Features + Classification Network}

Table \ref{tab:compare1} presents the results of the Whisper+Meanpooling method using models of different sizes, along with comparisons to relevant methods. The vote results reflect the comprehensive capability of the approach when considering multiple random seeds. The method using the Medium-sized Whisper encoder performed most optimally with an accuracy of 76.06\%. In contrast, the Large-sized model demonstrated a higher potential upper limit under certain random seeds and reached an accuracy of 78.87\%. This indicates that the Whisper encoder exhibits strong representational capabilities for audio in the context of AD detection tasks.

\begin{table}[htp]
  \caption{Comparison of Whisper+Meanpooling using different model sizes.}
  \label{tab:compare1}
  \centering
  \scalebox{0.9}{
  \begin{tabular}{lcccc}
    \toprule
    \multirow{2}{*}{\textbf{Method}}&\multirow{2}{*}{\hspace{1em}}  & \multirow{2}{*}{\textbf{Accuracy (\%)}} & \multicolumn{2}{c}{\textbf{F1 score (\%)}}               \\
    ~ & ~ & ~ & AD & CN \\
    \midrule
    eGeMAPS+SVM \cite{luz2021detecting}&& 64.79 & - & -    \\

    wav2vec2.0+TB \cite{pan2021using} && 74.65 & 72.73 & 76.32   \\
    \midrule
    \midrule
    \multirow{2}{*}{Whisper Base+Meanpooling} & vote & 70.42& 68.66& 72.00  \\
    ~ & best & 71.83& 70.59& 72.97  \\
    \midrule
    \multirow{2}{*}{Whisper Small+Meanpooling} & vote & 71.83& 69.69& 73.69  \\
    ~ & best & 74.65& 71.87& 76.92  \\
    \midrule
    \multirow{2}{*}{Whisper Medium+Meanpooling} & vote & 76.06& 73.85 & 77.92  \\
    ~ & best & 76.06& 73.01& 78.48  \\
     \midrule
    \multirow{2}{*}{Whisper Large+Meanpooling} & vote & 74.65& 70.97& 77.50  \\
    ~ & best & 78.87& 74.58 & 81.93  \\
    \bottomrule
  \end{tabular}
  }
\end{table}

\subsection{Linguistic Features + Language Model}

Table \ref{tab:compare2} presents the results of the Whisper ASR + RoBERTa method using both Base and Large-sized downstream language models, along with comparisons to relevant methods. The findings indicate that the Large-sized RoBERTa model, which has a greater number of parameters, is capable of extracting more comprehensive information from the text for AD detection compared to the Base model. The vote results and the best results with different random number seeds had better results, with a vote accuracy of 80.28\%, while the best random number seeded individual model had an accuracy of 85.92\%. Without any manual intervention on the transcripts, this result is better than the wav2vec2.0+BERT model.

\begin{table}[htp]
  \caption{Comparison of Whisper ASR+RoBERTa using different model sizes.}
  \label{tab:compare2}
  \centering
  \scalebox{0.9}{
  \begin{tabular}{lcccc}
    \toprule
    \multirow{2}{*}{\textbf{Method}}&\multirow{2}{*}{\hspace{1em}}  & \multirow{2}{*}{\textbf{Accuracy (\%)}} & \multicolumn{2}{c}{\textbf{F1 score (\%)}}               \\
    ~ & ~ & ~ & AD & CN \\
    \midrule
 Google ASR+SVM \cite{luz2021detecting}& &77.46   & -  & -   \\
   wav2vec2.0 ASR+BERT \cite{zhu2021wavbert} & &73.24 &  71.64 & 74.67   \\
    wav2vec2.0 ASR+BERT+pauses \cite{zhu2021wavbert} & &83.10  & 81.82 & 84.21   \\
    \midrule
    \midrule
    \multirow{2}{*}{Whisper ASR+RoBERTa Base} & vote &76.06 & 70.17& 80.00\\
    ~ & best & 80.28 & 78.13& 82.05 \\
    \midrule
    \multirow{2}{*}{Whisper ASR+RoBERTa Large} & vote &80.28 & 78.13& 82.05\\
    ~ & best & 85.92 & 85.30& 86.49 \\
    \bottomrule
  \end{tabular}
  }
\end{table}

In addition, some related work has attempted to modify transcripts to improve the performance of the model. The method of adding pause information involves encoding the pause features of the audio into the text, allowing downstream language models to learn certain speech features and achieve better results \cite{gomezzaragoza23_interspeech,zhu2021wavbert,Wang2025}. In our experiments, we found that certain symbols in Whisper's transcripts may predict pausing information similar to this. Therefore, we conducted a series of analyses of Whisper's transcripts to explore which factors might be key in determining AD.

\subsubsection{Transcription Text Processing}

Based on the results, it was essential to perform some analysis to get the reasons why the transcriptional results of Whisper are more applicable to cognitive ability detection and what additional information the downstream RoBERTa model would focus on from that transcription.

We did a series of processing on the text transcribed by Whisper before inputting it to RoBERTa for testing. First, all punctuation marks in the transcription were removed; then, all text was forced to be lowercase; finally, the transcribed exclamations and interjections, such as \emph{um, mm, shh, ah}, etc., were also removed. Table \ref{tab:tp_example} shows examples of a transcribed text after multiple processing.

\begin{table*}[htp]
  \caption{Examples of a transcribed text after processing. }
  \label{tab:tp_example}
  \centering
  \begin{tabular}{p{4cm}p{13cm}}
    \toprule
    \textbf{Text Processing}  & \textbf{Processed Text}                \\
    \midrule
    (1): Original transcripts & I just want you to tell me everything that you see happening in that picture. Everything that's going on there. Um... Cookie jar. Mmhmm. And he's... Stepping on a... Well, he's on a stool. But it's... He's going overboard. And the water's running out of the... Sink. And... And a... sit. Mm. Mm. Mm. Mm. Okay. Is that everything you see happening? Yes. Okay. Bye.      \\
    \midrule
    (2): (1) + Remove all punctuation in transcripts & I just want you to tell me everything that you see happening in that picture Everything that's going on there Um Cookie jar Mmhmm And he's Stepping on a Well he's on a stool But it's He's going overboard And the water's running out of the Sink And And a sit Mm Mm Mm Mm Okay Is that everything you see happening Yes Okay Bye \\
    \midrule
    (3): (2) + Text lowercase & i just want you to tell me everything that you see happening in that picture everything that's going on there um cookie jar mmhmm and he's stepping on a well he's on a stool but it's he's going overboard and the water's running out of the sink and and a sit mm mm mm mm okay is that everything you see happening yes okay bye \\
    \midrule
    (4): (3) + Remove all interjections and exclamations & i just want you to tell me everything that you see happening in that picture everything that's going on there cookie jar and he's stepping on a well he's on a stool but it's he's going overboard and the water's running out of the sink and and a sit okay is that everything you see happening yes okay bye \\

    \bottomrule
  \end{tabular}
\end{table*}

Table \ref{tab:tp_result} displays the corresponding results after processing the text. The removal of all punctuation marks from the text led to a noticeable decline in both the best model results and the vote outcomes, indicating that punctuation can provide valuable information for diagnosing cognitive abilities. For instance, ellipsis (...) signifies semantic interruptions or pauses in speech. On the other hand, the conversion of text to lowercase resulted in a slight decrease in the model's vote outcomes. This decline may be attributed to the model's difficulty in distinguishing the beginnings and endings of sentences following the removal of punctuation and the conversion to lowercase. Additionally, when interjections and exclamatory words were further eliminated from the text, the model's vote results experienced another minor decline. This observation suggests that the model may partially rely on these types of words as one of the criteria for assessing cognitive abilities.

\begin{table}[htp]
  \caption{The results corresponding to the transcribed text after processing in terms of Accuracy (\%). }
  \label{tab:tp_result}
  \centering
  \begin{tabular}{lll}
    \toprule
    \textbf{Text Processing}  & \textbf{best}  & \textbf{vote}                \\
    \midrule
    (1): Original transcripts & 85.92 &  80.28     \\
    (2): (1) + Remove all punctuation in transcripts & 80.28 & 73.24      \\
    (3): (2) + Text lowercase & 80.28 & 71.83     \\
    (4): (3) + Remove all interjections and exclamations &80.28  & 70.42 \\
    \bottomrule
  \end{tabular}
\end{table}

\subsubsection{Analysis of Iconic Words}

From the results in Table~\ref{tab:tp_result}, we can conclude that punctuation and interjections in transcribed texts are more informative for cognitive ability testing tasks and have the potential to become iconic words. We further counted the number of occurrences of these words in training sets.

From Fig. \ref{fig:analysis}, we can get a preliminary conclusion that AD patients may show more interjections as well as more semantic interruptions during the description of pictures and these words or punctuation marks are captured by the Whisper model.

\begin{figure}[htb]
  \centering
  \includegraphics[width=240px]{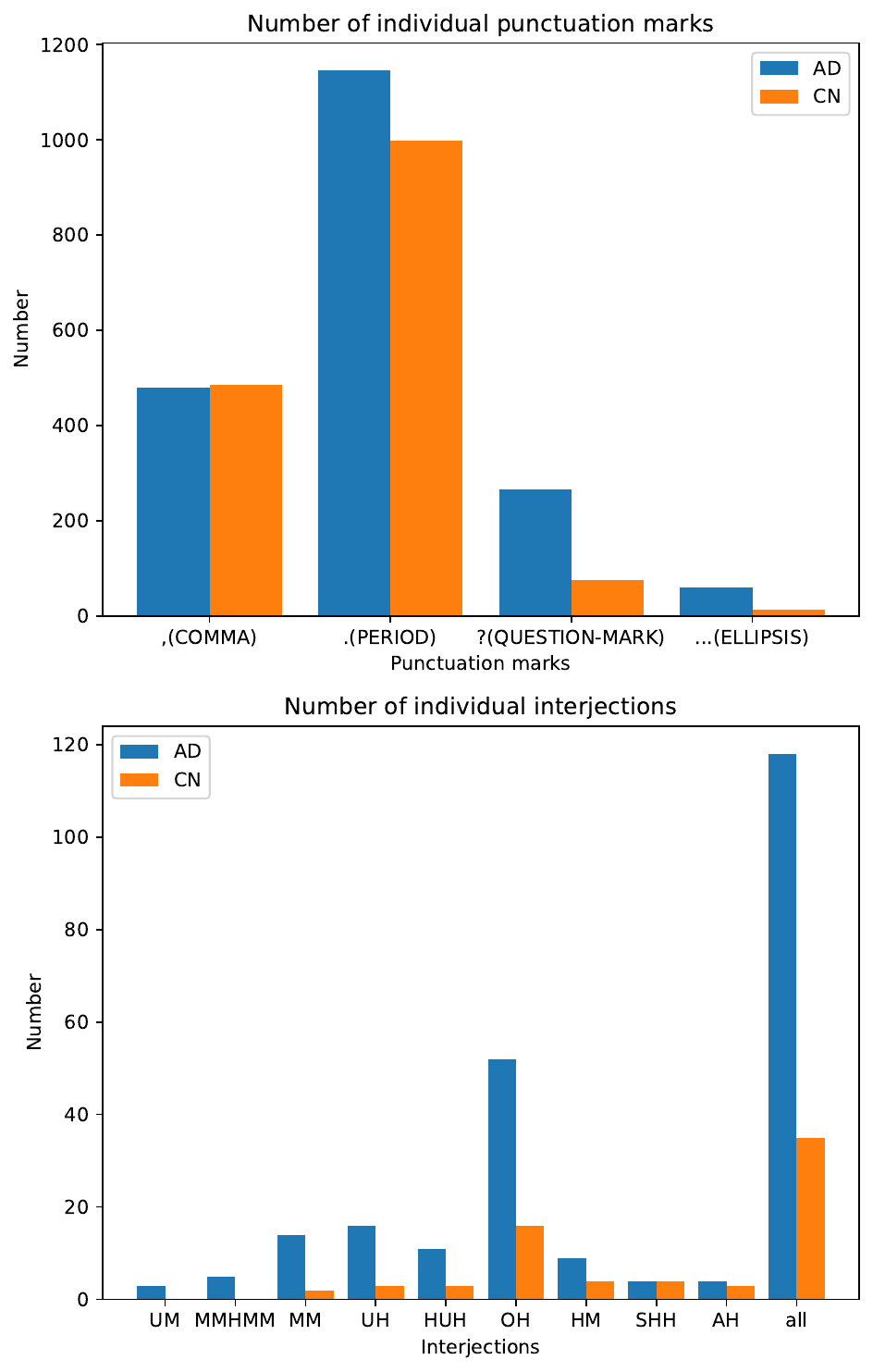}
  \caption{The number of occurrences of individual punctuation marks and interjections in the training sets of ADReSSo.}
  \label{fig:analysis}
\end{figure}

We also tried an interesting experiment: we only judge the results according to whether a series of words or punctuation marks appear in the text. The detected word list is \emph{ [...,um,mmhmm,mm,uh,huh,oh,hm,hum,shh,ah]}. If at least one of these words appears in the transcribed text, we will rudely judge them as AD patients. During this process, we did not do any training. Surprisingly, this method can achieve 61.45\% accuracy in training set and 64.79\% accuracy in test set, which is even higher than some baseline systems under this task. This suggests that these words in the list have some degree of iconicity for cognitive ability testing.

\subsection{Transfer Learning}

Table \ref{tab:leaderboard} summarizes the results of our method compared to other relevant methods on the ADReSSo test set. Without ASR transcriptions, the Whisper-TL method achieved an accuracy of 77.46\%, outperforming methods that extract traditional audio features or representations from unsupervised pretraining models. For the Whisper Medium+Meanpooling method, which also utilises the Whisper encoder, Whisper-TL is further improved. With ASR transcriptions, the Whisper-TL-FTP method achieved an accuracy of 85.92\%, which is also better than various cascaded systems. The Whisper-TL-FTP method effectively utilizes information from both the audio and semantic levels without adding any additional layers or models. When using the same ASR transcriptions from Whisper, it outperforms the pretrained language model RoBERTa by a relative margin of 7.0\%, demonstrating the effectiveness of the Whisper-TL-FTP method. 
In addition, we also compared our method with the approach of adding pause information \cite{zhu2021wavbert}. 
Different from this method, our Whisper-TL-FTP does not do any manual intervention on the transcripts, but learns both speech and text information in a single model, which also extracts useful judgment information and achieves better results.

\begin{table*}[htb]
  \caption{Comparison with other methods on the ADReSSo test set.}
  \label{tab:leaderboard}
  \centering
  \scalebox{1}{
  \begin{tabular}{lccccccc}
    \toprule
    \multirow{2}{*}{\textbf{Method}}  & \multirow{2}{*}{\textbf{Accuracy (\%)}}  & \multicolumn{2}{c}{\textbf{Precision (\%)}} & \multicolumn{2}{c}{\textbf{ Recall (\%)}}  & \multicolumn{2}{c}{\textbf{F1 score (\%)}}               \\
    ~ & ~ & AD & CN & AD & CN & AD & CN \\
    \midrule
    \midrule
    \multicolumn{5}{l}{\textbf{Without ASR transcripts}} \\
    \midrule
    ADReSSo Baseline (eGeMAPS+SVM) \cite{luz2021detecting}& 64.79 & - & -  & -  & - & -  & -   \\
    wav2vec2.0+TB \cite{pan2021using} & 74.65 & 77.42 & 72.50  & 68.57 & 80.56 & 72.73 & 76.32   \\
    \textbf{Whisper Medium+Meanpooling} & 76.06& 80.00& 73.17& 68.57& 83.33& 73.85& 77.92  \\
    \textbf{Whisper-TL Medium} & 77.46& 74.36& 81.25& 82.86& 72.22& 78.38& 76.47  \\
    \midrule
    \midrule
    \multicolumn{5}{l}{\textbf{With ASR transcripts}} \\
    \midrule
    ADReSSo Baseline (Google ASR+SVM) \cite{luz2021detecting}& 77.46 & - & -  & -  & - & -  & -   \\
    ADReSSo Baseline (Late fusion) \cite{luz2021detecting}& 78.87 & 77.78 & 80.00 & 80.00  & 77.78 & 78.87 & 78.87   \\
    WavBERT (wav2vec2.0 ASR+BERT) \cite{zhu2021wavbert} & 73.24 & 75.00 & 71.79 & 68.57 & 77.78 & 71.64 & 74.67   \\
    WavBERT (wav2vec2.0 ASR+BERT+pauses) \cite{zhu2021wavbert} & 83.10 & 87.10 & 80.00 & 77.14 & 88.89 & 81.82 & 84.21   \\
    \textbf{Whisper ASR+RoBERTa Large} & 80.28 & 86.21& 76.19& 71.43& 88.89& 78.13& 82.05\\
    \textbf{Whisper-TL-FTP Medium} & 85.92& 83.78& 88.24& 88.57& 83.33& 86.11& 85.71  \\
    \bottomrule
  \end{tabular}
  }
\end{table*}

To visually demonstrate the consistency and robustness of the improvements, we have added a violin plot in Fig. \ref{fig:comparison4}. This plot shows that the performance distribution of our FTP method is consistently higher than that of the other methods.

\begin{figure}[htb]
  \centering
  \includegraphics[width=240px]{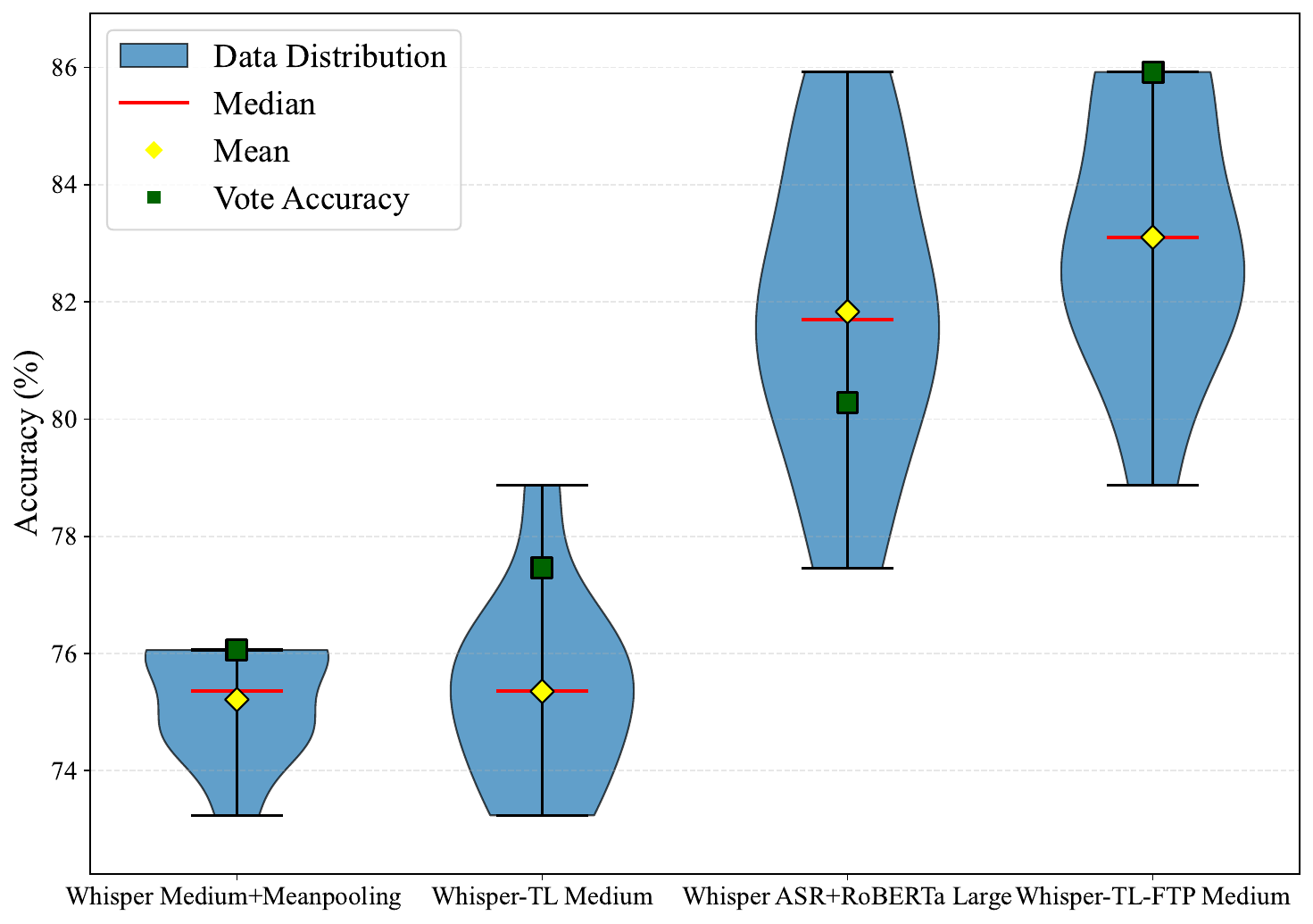}
  \caption{The violin plot comparison with other methods on the ADReSSo test set.}
  \label{fig:comparison4}
\end{figure}

The summarized results on the ADReSSo test set using transfer learning with different sizes of Whisper models (Base, Small, Medium, and Large) are presented in Table \ref{tab:compare}. It can be observed that when using the Base-sized model, there is a slight decrease in performance when employing FTP. However, for the Small-sized and larger sized models, utilizing FTP leads to consistent performance improvements, with relative enhancements ranging from approximately 1.8\% to 11\%. This reveals that in transfer learning with Whisper models having more parameters, employing FTP allows the model to effectively learn from the prompt text, thereby assisting in AD detection. On the other hand, when the model has fewer parameters, it might not effectively leverage the prompt text information, resulting in performance degradation.
When comparing the overall transfer learning effects across different model sizes, the Medium-sized model achieves the best results in terms of accuracy and F1 score. This suggests that when selecting the model size for transfer learning with Whisper, it should be sufficiently large but not excessively so. Having appropriate parameters enables the model to better utilize audio information and prompt texts without leading to significant overfitting.

\begin{table}[htb]
  \caption{Comparison of Whisper-TL and Whisper-TL-FTP using different model sizes.}
  \label{tab:compare}
  \centering
  \scalebox{1}{
  \begin{tabular}{lcccc}
    \toprule
    \multirow{2}{*}{\textbf{Method}}&\multirow{2}{*}{\hspace{1em}}  & \multirow{2}{*}{\textbf{Accuracy (\%)}} & \multicolumn{2}{c}{\textbf{F1 score (\%)}}               \\
    ~ & ~ & ~ & AD & CN \\
    \midrule
    \multirow{2}{*}{Whisper-TL Base} & vote & 74.65& 72.73 & 76.32  \\
    ~ & best & 81.69& 80.00& 83.12 \\
    \midrule
    \multirow{2}{*}{Whisper-TL Small} & vote & 77.46& 76.47& 78.38  \\
    ~ & best & 83.10& 81.25& 84.62 \\
    \midrule
    \multirow{2}{*}{Whisper-TL Medium} & vote & 77.46& 78.38& 76.47  \\
    ~ & best & 78.87& 77.61& 80.00 \\
    \midrule
    \multirow{2}{*}{Whisper-TL Large} & vote & 74.65& 74.29& 75.00  \\
    ~ & best & 78.87& 78.26&79.46 \\
    \midrule
    \midrule
    \multirow{2}{*}{Whisper-TL-FTP Base} & vote & 71.83& 74.36& 68.75  \\
    ~ & best & 74.65& 76.32& 72.73  \\
    \midrule
    \multirow{2}{*}{Whisper-TL-FTP Small} & vote & 78.87& 79.46& 78.26  \\
    ~ & best & 78.87& 78.87& 78.87  \\
    \midrule
    \multirow{2}{*}{Whisper-TL-FTP Medium} & vote & 85.92& 86.11&85.71  \\
    ~ & best & 85.92& 86.11& 85.71  \\
    \midrule
    \multirow{2}{*}{Whisper-TL-FTP Large} & vote & 80.28& 81.58& 78.79  \\
    ~ & best & 84.51& 84.50& 84.50  \\
    \bottomrule
  \end{tabular}
  }
\end{table}

\subsection{Multilingual Joint Training and Fine-Tuning}

Table \ref{tab:mjpt} lists the performance test results of the Whisper-TL model on different language test sets after joint training on the ADReSSo , NCMMSC-AD, and Ivanova datasets. We show the vote and best results for different test sets as well as for a mixture of the three. The jointly trained model demonstrates commendable detection accuracy across three test sets, as well as a mixed test set, indicating its ability to capture general audio features that serve as a basis for AD detection. This reinforces the effectiveness of the Whisper-TL method. Specifically, the vote accuracy of the model on the ADReSSo dataset is recorded at 74.65\%. While this represents a slight decrease from the accuracy of 77.46\% achieved by models trained on individual datasets, it is influenced by multilingual multitasking training, which makes the model not aim at a single target domain.

\begin{table}[htb]
    \centering
    \caption{The performance of the multilingual trained Whisper-TL model on different test sets.}
    \label{tab:mjpt}
    \begin{tabular}{ccccc}

    \toprule 
        \multirow{2}{*}{\textbf{Test Set}}&\multirow{2}{*}{\hspace{3em}} & \multirow{2}{*}{\textbf{Accuracy (\%)}}   &  \multicolumn{2}{c}{\textbf{F1 score (\%)}}   \\ 
        
         & &  & AD & CN\\ 
        \bottomrule
        \toprule 
         \multirow{2}{*}{ADReSSo}  & vote &74.65& 75.67& 73.52  \\ 
            & best  &76.06& 75.36& 76.72     \\
       \midrule
       \multirow{2}{*}{NCMMSC-AD} & vote &87.39& 90.32& 81.93 \\ 
              & best   &88.24& 90.91& 83.33   \\
              \midrule
        \multirow{2}{*}{Ivanova}  & vote &75.44& 72.00& 78.13\\ 
             & best  &80.70& 78.43&82.54   \\
        \midrule
       \multirow{2}{*}{mix-dataset} & vote & 80.57& 82.74& 77.78 \\ 
             & best   &81.38& 83.09& 79.28\\
    \bottomrule
    \end{tabular}
\end{table}

Table \ref{tab:adm} presents the experimental results of AD detection on the extremely low-resource Greek ADReSS-M dataset. When training solely on the limited Greek data, the Whisper-TL approach struggles to capture meaningful information, resulting in an accuracy of only 52.17\%, which is nearly equivalent to random guessing. Although the introduction of global English text prompts improves the accuracy by 4.35\%, these findings indicate that achieving reliable detection with such a low-resource dataset remains challenging.
When the multilingual pre-trained model is directly applied to the Greek test set, there is an analogous improvement of 4.35\% compared to the single-language training. After performing FTP-enhanced fine-tuning, the model demonstrates some adaptation to the Greek language and task, yielding an accuracy improvement despite the scarcity of data. The aggregated vote result is treated as the primary metric and reaches 60.87\% accuracy, an increase of 8.70 percentage points from the initial baseline, while the best random seed achieves 67.39\% accuracy.

\begin{table}[htbp]
    \centering
    \caption{Comparison of diagnostic results of different methods on the ADReSS-M Greek dataset.}
    \label{tab:adm}
    \begin{tabular}{ccccc}

    \toprule 
        \multirow{2}{*}{Method}&\multirow{2}{*}{\hspace{1em}} & \multirow{2}{*}{Accuracy (\%)}  &  \multicolumn{2}{c}{F1 score (\%)}   \\ 
        
         & & & AD & CN \\ 
        \midrule
         Whisper-TL & vote &52.17&	66.67& 15.38 \\ 
        (Greek training)& best  &54.35& 67.69& 22.22    \\
       \midrule
       Whisper-TL-FTP & vote &56.52& 54.55& 58.33 \\ 
       (Greek training) & best   &60.87& 59.09& 62.50 \\
              \midrule
        Whisper-TL  & vote &56.52&47.37&62.96\\ 
        (Multilingual training) & best  &58.70& 57.78& 59.57     \\
        \midrule
       Whisper-TL \\
        (Multilingual training) & vote &60.87 & 64.00& 57.14 \\ 
        + FTP-enhanced fine-tuning    & best   &67.39& 65.12& 69.39\\
    \bottomrule
    \end{tabular}
\end{table}

\section{Limitations and Discussions}

This study explores innovative ways to harness the power of large-scale pre-trained model Whisper for AD detection, demonstrating the potential of both its acoustic representations and its generated transcripts, enhanced by our novel FTP mechanism. However, the journey toward developing robust, clinically deployable speech-based screening tools for AD remains challenging. Several key limitations need to be addressed in the future work:

1) The nature of speech as a biomarker: Speech can be influenced by numerous non-pathological factors, including age, education, emotional state, and environmental conditions, which may confound disease-specific patterns.

2) Inherent biases in foundation models: Pre-trained models like Whisper may carry biases related to demographic or linguistic characteristics, potentially affecting fairness and generalizability across diverse patient populations.

3) Challenges in modeling long-context speech: Effectively capturing and analyzing extended conversational contexts remains a technical challenge, particularly when aiming to model nuanced cognitive and linguistic changes over time.

4) Multilingual generalization under data scarcity: While Whisper supports multiple languages, adapting its clinical utility across linguistically diverse populations is difficult when labeled data are limited.

5) Mixed-speaker content in clinical recordings: In our current implementation, the full transcript used for the FTP prompt is an undifferentiated mix of both speakers' utterances. Consequently, lexical or prompt patterns from the experimenter's speech could act as a potential confounding factor, inadvertently influencing the model's assessment of the patient's cognitive state.

6) Restriction to the audio modality: While we focus on leveraging the rich information in the acoustic and linguistic domains, the assessment of cognitive decline in clinical practice is inherently multimodal. Valuable visual cues, such as facial expressions, eye contact, and gestures during speech, are not utilized in our current audio-only framework. Integrating this complementary visual information could potentially lead to more robust and comprehensive detection models in the future.

7) Dataset bias and limited external validation: The current results are based on publicly available AD datasets, which may not fully capture the demographic and linguistic diversity of broader clinical populations. While our framework demonstrates strong performance on these benchmarks, its generalizability to real-world clinical settings remains to be established. Extensive external validation is therefore essential, requiring testing on larger, independently collected cohorts across diverse languages, ethnicities, and clinical environments.

While Whisper offers a powerful starting point, overcoming these methodological hurdles is paramount for realizing the potential of speech-based digital biomarkers in transforming Alzheimer's disease diagnosis and monitoring.

\section{Conclusion}

This study establishes a novel paradigm for AD detection through strategic adaptation of Whisper, a multilingual speech recognition model, demonstrating three key advancements in computational neurolinguistic analysis. First, we investigated conventional methodologies through dual-channel analysis: 1) acoustic feature extraction via Whisper embeddings for downstream classification, and 2) linguistic pattern recognition through fine-tuned text models using Whisper-generated transcripts. Both approaches yielded performance improvements over established baselines, confirming Whisper's dual utility in paralinguistic and semantic analysis.

Our primary innovation, the Whisper Transfer Learning framework (Whisper-TL), eliminates architectural modifications while fully leveraging the model's pretrained capabilities. The integration of Full-Transcript Prompting (FTP) mechanism addresses critical limitations in contextual speech processing by establishing cross-segment semantic coherence through complete dialogue anchoring. This approach achieved state-of-the-art performance on the ADReSSo dataset (85.92\% accuracy, 86.11\% F1-score), with FTP-enhanced configurations demonstrating 1.8\%-11\% relative improvements across multiple model sizes. Notably, our architecture preservation strategy (no added layers/external modules) maintains computational efficiency critical for clinical deployment.

Furthermore, we pioneer multilingual joint training protocols for AD detection in low-resource linguistic scenarios. On the ADReSS-M dataset, the aggregated vote result is treated as the primary metric and achieves 60.87\% accuracy, while the best random seed achieves 67.39\% accuracy; our framework outperformed the monolingual baselines. This breakthrough demonstrates the viability of cross-linguistic transfer learning for early AD screening in linguistically diverse populations---a crucial advancement given aging demographics in multilingual societies.

Despite these promising results, several practical deployment and clinical validation challenges remain. From a technical perspective, successful integration into existing healthcare systems requires addressing data privacy compliance, device standardization, and user-friendly design. Furthermore, the generalizability of our model to real-world settings demands rigorous evaluation. From a clinical standpoint, conducting prospective longitudinal studies is critical to validate the predictive power of speech-based biomarkers for tracking disease progression and to establish appropriate monitoring schedules. Additionally, regulatory certification pathways must be developed to facilitate clinical adoption. Overcoming these challenges will require close collaboration among researchers, clinicians, and regulatory bodies to translate this framework into routine clinical practice.

As a prescreening tool, our method has the potential to facilitate the identification and prioritization of high-risk individuals for in-depth speech biomarker assessment, thereby optimizing the allocation of limited clinical resources. 
Notably, this approach may help address some practical limitations of existing screening modalities---MoCA requires in-person administration by trained personnel, and ApoE4 genotyping involves specialized laboratory procedures---both of which are difficult to implement at population scale.

It could serve as a low-cost, automated initial assessment administered during routine primary care visits or geriatric check-ups. The system's output should not be a standalone diagnostic but rather a decision-support aid. Its purpose is to flag individuals with a high likelihood of cognitive impairment, prompting a referral for a comprehensive, gold-standard clinical evaluation by a specialist, which may include MoCA, ApoE4 testing, neuroimaging, or other biomarkers.

With further validation, the Whisper-generated results may potentially be integrated into clinical workflows as decision-support adjuncts to standard neuropsychological evaluations. However, the current evidence supports only a prescreening or decision-support role,  prospective clinical studies and external validation are still required before claims about improved diagnostic accuracy can be made.
Notably, our automated speech analysis approach may also help reduce inter-rater variability and the burden of repetitive assessments on clinicians---a potential advantage in large-scale population studies and long-term care settings where longitudinal cognitive monitoring is essential. 

\section*{References}

\bibliographystyle{IEEEtran_link}
\bibliography{AD_Whisper}

\end{document}